\documentclass[reprint,aps,prapplied,superscriptaddress,longbibliography,nofootinbib,floatfix]{revtex4-2}

\usepackage[T1]{fontenc}
\usepackage[utf8]{inputenc}
\usepackage{textcomp}
\usepackage{lmodern}
\usepackage{graphicx}
\usepackage{placeins}
\usepackage{amsmath,amssymb}
\usepackage{siunitx}
\usepackage{xcolor}
\usepackage[colorlinks=true,allcolors=blue]{hyperref}
\usepackage[resetlabels]{multibib}
\newcites{S}{Supplementary References}
\MakeRobust\citeS 
\newcounter{snote}

\newlength{\sfigw}
\newcommand{\sfigure}[4][\linewidth]{%
  \setlength{\sfigw}{#1}\ifdim\sfigw>\linewidth\setlength{\sfigw}{\linewidth}\fi
  \begin{figure}[htbp]\centering
    \includegraphics[width=\sfigw]{#2}
    \caption{\textbf{#3} #4}
  \end{figure}}

\ifdefined\pdfsuppressptexinfo\pdfsuppressptexinfo=-1\fi %
\begin{document}

\raggedbottom 
\makeatletter\let\thebibliography\rtx@thebibliography\let\endthebibliography\endrtx@thebibliography\makeatother

\title{3D Printing of Crystalline Silicon Nanostructures}

\author{M.\,G.~Mikulicz}
\email{mgrmi@dtu.dk}
\affiliation{DTU Electro, Technical University of Denmark, 2800 Kongens Lyngby, Denmark}
\affiliation{NanoPhoton - Center for Nanophotonics, Technical University of Denmark, 2800 Kongens Lyngby, Denmark}
\author{E. Semenova}
\affiliation{DTU Electro, Technical University of Denmark, 2800 Kongens Lyngby, Denmark}
\affiliation{NanoPhoton - Center for Nanophotonics, Technical University of Denmark, 2800 Kongens Lyngby, Denmark}

\begin{abstract}
	Devices based on three-dimensional light-matter interaction require control of light at the nanoscale in all spatial dimensions, in a material with a high refractive-index contrast. Here, we introduce a method for 3D printing of crystalline silicon with features down to \qty{20}{\nano\metre}. Individual cross-section layers are patterned in silicon-on-insulator by electron-beam lithography and assembled into 3D structures by transfer printing. We use this method to fabricate a 3D c-Si photonic crystal with an air fraction of 46\%, a metalens and calibration structures. The devices were printed on SOI chips, glass, silicon waveguides and single-mode fibres. A 3D printed six-layer photonic crystal converts up to nearly half of transmitted light into the orthogonal polarization, about seven times more than for a single layer. This method provides a versatile fabrication and research platform for 3D nanophotonic devices.
\end{abstract}

\maketitle

\section*{Introduction}
Nanofabrication of a high-index material in three dimensions (3D) enables control of the propagation, polarization and emission of light in every direction. With a complete photonic band gap, such a structure can trap light and route it along any path~\cite{Yablonovitch1987,John1987}.

Crystalline silicon (c-Si) combines one of the highest refractive indices with low loss in the near infrared, and nanofabrication on \qty{300}{\milli\metre} wafers. It is the material for nearly all digital processing and for integrated photonics. Silicon photonics, however, mostly patterns a single layer of a silicon-on-insulator (SOI) wafer, whereas modern transistors and memory are already 3D structures.

Existing 3D methods write freeform structures in polymers and in oxides with refractive indices up to about 2.6~\cite{Deubel2004,Wen2021,Zhang2024}, or build high-index crystals with restricted geometries and substrates. Polymers must be converted into a higher-index material for a complete band gap~\cite{Staude2010}. High-index crystals have been built layer by layer by wafer fusion~\cite{Noda2000} or planar processing~\cite{Qi2004}, or written and etched inside silicon wafers~\cite{Tokel2017,LaserSi2024,vandenBroek2012}. Stacking layers uses mature in-plane lithography. Semiconductor plates have been stacked inside a scanning electron microscope (SEM)~\cite{Aoki2003,Aoki2008}, and 2D layers aligned to \qty{10}{\nano\metre} in SEM~\cite{Haas2022}. Elastomeric stamps have assembled micrometre-sized silicon blocks into 3D microstructures~\cite{Keum2012,ZhangY2014} and semiconductor nanomembranes into lasers on silicon~\cite{Yang2012}. Single-crystal membranes have been transferred onto photonic circuits~\cite{Meng2026}. Structures written with two-photon polymerization, including shrunk silica lattices, have been transfer-printed onto chips, lenses and fibre facets~\cite{Chen2026}. Silicon and silicon nitride membranes, however, have been stacked without precise placement~\cite{Ghadarghadr2011,Patel2011,Fucetola2013} or, carried on dissolvable polymer films, into a woodpile with rods \qty{1.4}{\micro\metre} wide~\cite{Wu2014}. Laser-steered deposition grows curved single-crystal silicon nanostructures~\cite{Yang2026}.

To our knowledge, no technique yet prints freeform 3D c-Si structures rapidly, with features and placement errors of tens of nanometres, on variety of substrates and within the thermal budget of complementary metal-oxide-semiconductor (CMOS) back-end processing.

\begin{figure}
	\centering
	\includegraphics[width=\columnwidth]{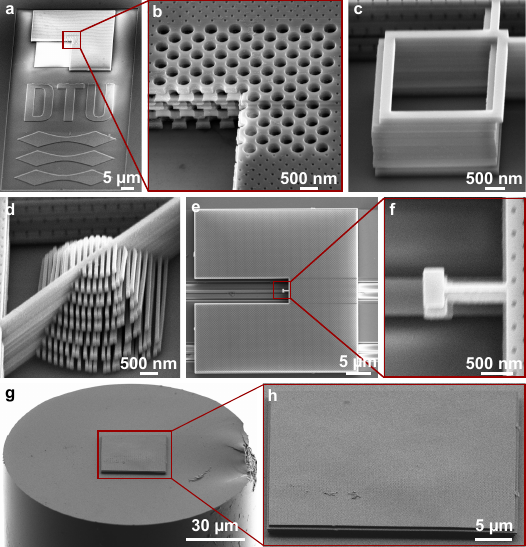}
	\caption{\textbf{3D printed c-Si nanostructures.} \textbf{a}, Tilted SEM view of a 3D c-Si photonic crystal printed on an SOI chip prepatterned with the DTU logo. \textbf{b}, Zoom of \textbf{a}, showing the crystal cross-section. \textbf{c}, Hollow calibration cube. \textbf{d}, \mbox{c-Si} metalens. \textbf{e}, Alignment calibration structure printed on a single-mode silicon waveguide. \textbf{f}, Zoom of \textbf{e}. \textbf{g}, Eight-layer 3D photonic crystal printed near the centre of the cleaved facet of a single-mode fibre. \textbf{h}, Zoom of \textbf{g}.}
	\label{fig:fig1}
\end{figure}
\begin{figure*}
	\centering
	\includegraphics[width=\textwidth]{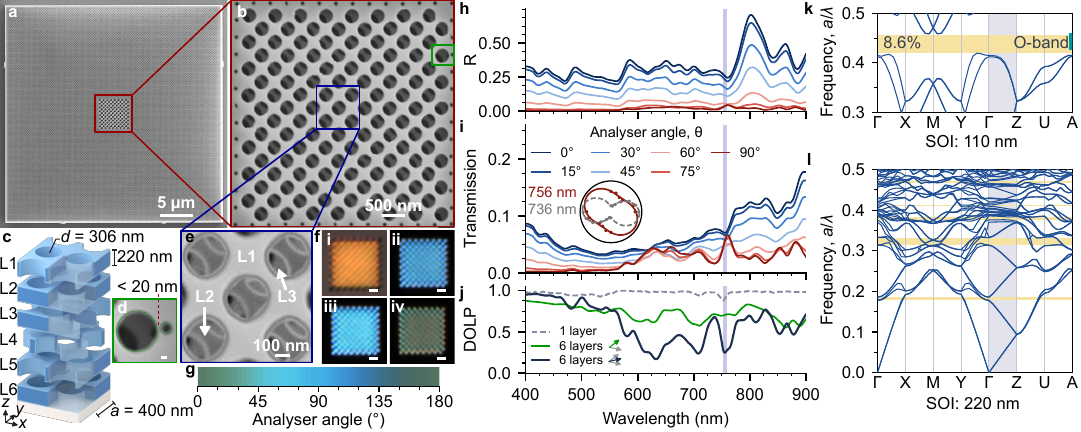}
	\caption{\textbf{Optical properties of six-layer silicon photonic crystals.} \normalfont\fontsize{7.6}{9}\selectfont\ \textbf{a}, Top-view SEM image of the crystal. \textbf{b}, Freeform region. \textbf{c}, Stack schematic. \textbf{d}, Zoom of the green box in \textbf{b}: a silicon feature narrower than \qty{20}{\nano\metre} between a large and a small hole. \textbf{e}, Zoom of the blue box in \textbf{b}, contrast enhanced, showing layers L2 and L3. \textbf{f}, Bright-field (i) and dark-field micrographs between a polarizer and an analyser (ii--iv). \textbf{g}, Dark-field colour versus analyser angle. \textbf{h},\textbf{i}, Reflection (\textbf{h}) and transmission (\textbf{i}) of a six-layer crystal on glass for input polarized at \ang{45} to the lattice axes, at analyser angles $\theta$ of 0 to \ang{90} from the polarizer; shaded band, resonance near \qty{756}{\nano\metre} (guide to the eye). Inset in \textbf{i}, transmission versus analyser angle at \qty{756}{\nano\metre} (solid) and \qty{736}{\nano\metre} (dashed); lines, fits; dots, data. \textbf{j}, Degree of linear polarization of the transmitted light for six layers, with the polarizer at \ang{45} and \ang{0} to a lattice axis, and for one layer. \textbf{k}, Band structure of a design with hole diameter $0.95a$ and layer thickness $0.19a$: complete gap of 8.6\% (yellow) covering the O-band (teal) from \qty{1268}{\nano\metre}. \textbf{l}, Band structure of the crystal in \textbf{c}; yellow, stop bands at normal incidence ($\Gamma$--Z, grey). Scale bars: \qty{50}{\nano\metre} (\textbf{d}), \qty{2}{\micro\metre} (\textbf{f}).}
	\label{fig:fig2}
\end{figure*}

High-index-contrast nanodevices built from stacked layers benefit from a large air fraction, yet empty regions reduce the van der Waals adhesion between the silicon layers. For the inverse-diamond (mesh-stack) design~\cite{Lu2012}, whose layers have an air fraction of 67\%, the contact area between successive layers is only 13\% of that of an unpatterned membrane. In addition, without closed-loop positioning, every stage movement adds to the placement error between layers.

Here, we transfer-print device membranes (coupons) that combine a nearly solid frame for adhesion with a freeform region at the centre. The frame keeps the contact area between layers large, while the freeform region can have a large air fraction. We define the coupons, with features down to \qty{20}{\nano\metre}, in the device layer of an SOI wafer, release them as membranes and stack them sequentially on a stamp. Finally, we transfer the whole 3D device from the stamp onto the target substrate.

With this method we printed a 3D photonic crystal with a diamond lattice (Fig.~\ref{fig:fig1}a,b), a hollow calibration cube with a footprint of \qtyproduct{3 x 3}{\micro\metre} and a height of \qty{1.76}{\micro\metre} (Fig.~\ref{fig:fig1}c), and a 3D metalens (Fig.~\ref{fig:fig1}d). To show compatibility with silicon photonics, we printed an alignment calibration structure (Fig.~\ref{fig:fig1}e,f) on a single-mode silicon waveguide. We also printed an eight-layer photonic crystal near the centre of the cleaved facet of a single-mode optical fibre (Supplementary Fig.~\ref{sfig:box}e).

\section*{Results}

\subsection*{Optical properties of 3D Photonic crystals}

To test the optical quality of the printed stacks, we characterized six-layer 3D photonic crystals with a diamond lattice, printed on SOI (Fig.~\ref{fig:fig2}a--g) and on glass (Fig.~\ref{fig:fig2}h--j). A top-view SEM image shows the whole crystal (Fig.~\ref{fig:fig2}a), and in the freeform region the second layer is visible (Fig.~\ref{fig:fig2}b). With digitally enhanced contrast, the third layer is also visible (Fig.~\ref{fig:fig2}e). Each layer is a \qty{220}{\nano\metre}-thick silicon membrane patterned with a square lattice of holes (period $a = \qty{400}{\nano\metre}$, hole diameter $d = \qty{306}{\nano\metre}$). Successive layers are shifted by half a period in a four-layer cycle (Fig.~\ref{fig:fig2}c), which places the holes on the sites of a diamond lattice stretched along the stacking axis~\cite{Lu2012}. A top-view SEM image gives an in-plane overlay error of 17 and \qty{30}{\nano\metre} between the two uppermost layers (along the two lattice axes), relative to the designed half-period shift (Supplementary Fig.~\ref{sfig:holesoverlay}). In bright-field reflection the crystal has a uniform colour across its area (Fig.~\ref{fig:fig2}f(i)), consistent with uniform stacking. In dark field, with linearly polarized illumination and an analyser, the reflection of the 3D stack changes with the analyser angle (Fig.~\ref{fig:fig2}f(ii)--(iv) and Fig.~\ref{fig:fig2}g). Regions with smaller holes showed no colour change (black outline in Fig.~\ref{fig:fig2}f(ii)--(iv)).

We measured reflection and transmission spectra of a second six-layer crystal, printed on a glass slide (Fig.~\ref{fig:fig2}h,i). For input polarized at \ang{45} to the lattice axes, a narrow resonance puts 47\% of the light transmitted by this crystal into the orthogonal polarization, $T_{90}/(T_{0}+T_{90}) = 0.47$ at \qty{758}{\nano\metre}, where $T_{\theta}$ is the transmission at analyser angle $\theta$ (Fig.~\ref{fig:fig2}i), and the degree of linear polarization (DOLP) drops from 0.68 at \qty{736}{\nano\metre} to 0.25 at \qty{756}{\nano\metre} (inset in Fig.~\ref{fig:fig2}i and Fig.~\ref{fig:fig2}j). A single membrane with the same lattice converts at most 6.7\%, at \qty{751}{\nano\metre} close to this resonance, about seven times less, and its DOLP falls only to 0.88 (Fig.~\ref{fig:fig2}j). At shorter wavelengths the six-layer crystal converts up to 50\% (at \qty{622}{\nano\metre}), and its DOLP reaches 0.17 at \qty{632}{\nano\metre}. Conversion depends on the input polarization relative to the lattice, where with the polarizer along a lattice axis, the DOLP of the six-layer crystal stays above 0.55 (Fig.~\ref{fig:fig2}j).

Rigorous coupled-wave analysis (RCWA) reproduces the measured transmission of printed stacks of one, two, four and six layers with smaller holes ($a = \qty{252}{\nano\metre}$, $d = \qty{94}{\nano\metre}$) between 400 and \qty{900}{\nano\metre}, with root-mean-square deviations of 0.033 to 0.072 (Supplementary Fig.~\ref{sfig:singlemodels}d--g). With the inputs of the RCWA model we calculated the photonic band structure of the fabricated crystal by plane-wave expansion (Fig.~\ref{fig:fig2}l). At normal incidence it has stop bands near 0.9, 1.25 and \qty{2.2}{\micro\metre}. A design for \qty{110}{\nano\metre} layers, with $a = \qty{580}{\nano\metre}$ and a hole diameter of $0.95a$, has a calculated complete gap of 8.6\%, between 1268 and \qty{1382}{\nano\metre} (Fig.~\ref{fig:fig2}k).

\begin{figure}[t]
	\centering
	\includegraphics[width=\columnwidth]{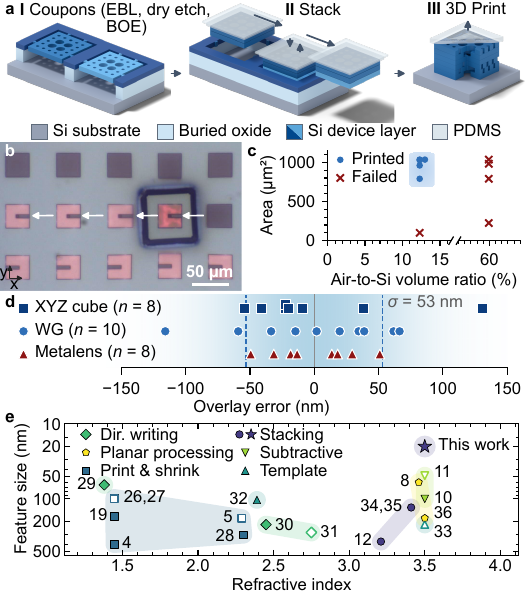}
	\caption{\textbf{3D printing.} \textbf{a}, Fabrication process: coupon fabrication, stacking, and 3D printing. \textbf{b}, Optical micrograph taken during fabrication, showing individual coupons on SOI and the PDMS stamp. White arrows show the stacking direction. \textbf{c}, Process window: combinations of coupon area and air-to-silicon volume ratio for which structures printed successfully (blue circles) or failed (red crosses). \textbf{d}, Overlay error of each printed layer in the calibration cube (XYZ cube), the stack on the waveguide (WG) and the metalens ($n$, number of layers). Dashed lines mark $\pm\sigma$, the standard deviation of all 26 layers ($\sigma = \qty{53}{\nano\metre}$). \textbf{e}, Narrowest feature inside a 3D structure versus refractive index at \qty{1300}{\nano\metre}, from refs~\cite{Wen2021,Bauer2023,Chen2026,Zhang2025,Zhang2024,Vyatskikh2020,Jin2022,Wong2006,Dey2026,Frolich2013,Staude2011,Takahashi2018,Tajiri2017,Aoki2003,vandenBroek2012,LaserSi2024,Qi2004,Fleming1999}; labels, reference numbers. Colour and marker give the fabrication method. Filled markers are widths stated in the cited work and open markers are widths derived from other reported dimensions or interpreted from a pitch, voxel size or headline value (refs~\cite{Zhang2025,Zhang2024,Dey2026,Staude2011,vandenBroek2012}).}
	\label{fig:fig3}
\end{figure}
\subsection*{3D Printing}
To fabricate the devices presented in Figs.~\ref{fig:fig1} and~\ref{fig:fig2}, we developed a three-step process (Fig.~\ref{fig:fig3}a). (I) We patterned each coupon in the device layer of an SOI chip by electron-beam lithography and deep reactive ion etching, and released the membranes from the buried oxide by wet etching (Methods). (II) A \qtyproduct{60 x 60}{\micro\metre} polydimethylsiloxane (PDMS) stamp (Fig.~\ref{fig:fig3}b) then picked up the released membranes one by one, each held on the previous one by van der Waals forces without adhesive or bonding. (III) Finally, we printed the finished stack onto the target. Printing one coupon takes on average \qty{8}{\second}, and an eight-layer device, including the final print, takes \qty{68}{\second} to print. A single print covers a freeform field of \qtyproduct{5 x 5}{\micro\metre} and a height of up to \qty{2.2}{\micro\metre}, ten layers of \qty{220}{\nano\metre}. 

Interlayer adhesion between coupons depends on their area and silicon fill fraction (Supplementary Note~\ref{sn:adhesion}), so we varied both parameters (Fig.~\ref{fig:fig3}c). Across 10 combinations of the two parameters, printing succeeded for coupon areas between 790 and \qty{1035}{\micro\metre\squared} and silicon fill fractions between 88 and 89\%. All structures in Figs.~\ref{fig:fig1} and~\ref{fig:fig2} were printed inside this window. The smallest coupons (\qty{100}{\micro\metre\squared}) and all coupons with 60\% total air fraction failed to print, which we attribute to insufficient van der Waals adhesion between the layers.

We measured the lateral position of each printed layer in tilted SEM images of three devices (Supplementary Note~\ref{sn:overlay}): the calibration cube (Supplementary Fig.~\ref{sfig:box}a--d), the stack on the waveguide (Fig.~\ref{fig:fig1}e,f and Supplementary Fig.~\ref{sfig:waveguide}) and the metalens (Supplementary Fig.~\ref{sfig:metalens}). Fig.~\ref{fig:fig3}d shows the placement error of each layer, its deviation along one in-plane direction from the mean position of the layers of its device. Over all 26 layers the placement error has a standard deviation of $\sigma = \qty{53}{\nano\metre}$, and the largest deviation, \qty{131}{\nano\metre}, is that of the top layer of the cube.

To relate this placement error to a complete gap, we displaced every layer of an eight-layer supercell of the O-band design of Fig.~\ref{fig:fig2}k by a Gaussian random offset with standard deviation $\sigma$ along each in-plane axis, following ref.~\cite{Lu2012}. Simulations predict that the gap keeps $88 \pm 6$\% of its width at $\sigma = \qty{10}{\nano\metre}$, but only $15 \pm 25$\% at $\sigma = \qty{50}{\nano\metre}$, close to the measured $\sigma$ (Supplementary Fig.~\ref{sfig:singlemodels}h).

Fig.~\ref{fig:fig3}e compares fabrication methods of 3D structures in inorganic materials by the narrowest feature size inside a 3D structure and the refractive index at \qty{1300}{\nano\metre}. Print-and-shrink methods report features of about 100 and \qty{170}{\nano\metre} in 3D silica lattices~\cite{Zhang2025,Chen2026} and a pitch of \qty{180}{\nano\metre}, an upper bound on the line width, in titania~\cite{Zhang2024}, but the index of these materials is at most 2.3 at this wavelength. Multi-photon lithography of hydrogen silsesquioxane, a material with an index of 1.38, writes lines of 65 to \qty{98}{\nano\metre} in a two-layer grid~\cite{Jin2022}. At indices above 3, crystals assembled from stacked GaAs and InP plates have features of 130 and \qty{370}{\nano\metre}~\cite{Takahashi2018,Aoki2003}. Planar processing built silicon crystals layer by layer on a wafer: rods \qty{180}{\nano\metre} wide in polycrystalline silicon~\cite{Fleming1999} and, in amorphous silicon, free-standing features of \qty{60}{\nano\metre}, with layers aligned to better than \qty{40}{\nano\metre} by seven aligned electron-beam exposures~\cite{Qi2004}. Silicon inverted from a template has features of about \qty{220}{\nano\metre}~\cite{Staude2011}. Etching crystalline silicon along two axes leaves walls of about 50 to \qty{150}{\nano\metre} between neighbouring pores, as derived from the reported pore radii~\cite{vandenBroek2012}. Such etching is, however, limited to geometries that can be cut from two directions. Our structures combine the index of crystalline silicon (3.50 at \qty{1300}{\nano\metre}) with features below \qty{20}{\nano\metre} wide in the patterned layers (Supplementary Note~\ref{sn:feature}), in any geometry that can be patterned layer by layer while staying connected to the adhesion region. 

\section*{Discussion}
Silicon devices process nearly all digital information, yet silicon photonic devices remain largely planar. Here, stacking prepatterned membranes of crystalline silicon produces freeform 3D structures from layers with features down to \qty{20}{\nano\metre}. Compared with the other routes to 3D structures in Fig.~\ref{fig:fig3}e, the process needs only planar lithography and about \qty{8}{\second} of printing per layer. Metal contacts, doped regions and other structures already on the source or target chip or fibre are not exposed to high temperatures or chemicals. Because the 3D structure is assembled on the stamp, the same stack can be printed on targets as different as a chip, a waveguide and a fibre facet. In the six-layer photonic crystal, 47\% of the transmitted light is in the orthogonal polarization at \qty{758}{\nano\metre} and the DOLP falls to 0.25 at \qty{756}{\nano\metre}, against 6.7\% and 0.88 for a single layer near the same wavelength.

We attribute the placement error mainly to the positioning accuracy of the motorized stages, although deformation of the stamp during pick-up may also contribute. Closed-loop alignment by image correlation, combined with piezoelectric stages, could reduce it to a few nanometres (Supplementary Note~\ref{sn:limits}). The device size and vertical resolution may be improved by mapping the transfer yield against coupon area, silicon fill fraction, the thicknesses of the buried oxide and of the device layer, surface roughness and the thickness non-uniformity of the SOI.

We printed the stack on a silicon waveguide (Fig.~\ref{fig:fig1}e,f) as a first step towards 3D vertical and edge couplers, where multilayer gratings and tapers aligned to a waveguide could couple light out of the chip plane or into fibres over a broader band at high efficiency~\cite{Sacher2014}. Rotating design layers in plane would add waveplate, circular-polarization~\cite{Takahashi2014} and chiral functions on chips and fibre facets. Point defects could form cavities for nanolasers~\cite{Tandaechanurat2011}. Three-dimensional topology optimization of silicon predicts dielectric cavities with a theoretical Purcell enhancement above $10^{11}$~\cite{Christiansen2026}. Template-assisted selective epitaxy~\cite{Schmid2015} could place a nanometre-sized III-V gain medium at the centre of a 3D complete-gap crystal. Two-dimensional materials could be placed on a central coupon, and O-band silicon T centres~\cite{Islam2023} could be implanted for 3D quantum nanophotonics. Embedded emitters would also allow tests of proposals for all-optical switching inside a 3D band gap~\cite{JohnFlorescu2001,MaJohn2009}. Additional limitations and outlook are discussed in Supplementary Note~\ref{sn:limits}.

A custom-built microscope with image-correlation alignment and piezoelectric stages, together with coupons patterned in silicon photonics foundries, would make this method straightforward to adopt for the fabrication of 3D nanophotonic devices.

{\small
\section*{Methods}

\subsection*{Sample fabrication}
Structures were fabricated on SOI substrates from Soitec with a nominal
\qty{220}{\nano\metre} crystalline silicon device layer on a \qty{2}{\micro\metre} buried oxide layer.
A \qty{180}{\nano\metre}-thick layer of the positive-tone electron-beam resist CSAR~62 (AR-P~6200, Allresist GmbH)
was spin-coated using an automated coater (Gamma~4M, S\"USS MicroTec) at
5500~rpm for \qty{60}{\second} and soft-baked at
\qty{180}{\celsius} for \qty{180}{\second}.

Patterns were defined by electron-beam lithography (JBX-9500FSZ, JEOL) at an
acceleration voltage of \qty{100}{\kilo\volt} with a beam current of
\qty{0.22}{\nano\ampere} and a base dose of \qty{260}{\micro\coulomb\per\centi\metre\squared}, with proximity-effect correction in BEAMER (GenISys). Exposure of 1000 coupons takes about \qty{6}{\minute}.
The exposed resist was developed in ZED-N50 in a spin processor (EDC, Laurell),
rinsed in isopropanol and dried in nitrogen.

The pattern was transferred into the silicon device layer by deep reactive ion etching (Pegasus, SPTS Technologies) with a CORE sequence~\cite{Nguyen2020}. Samples were etched for \qty{95}{\second} at a platen temperature of \qty{-19}{\celsius}. The remaining resist was removed in Microposit Remover 1165 for \qty{1}{\hour}, followed by cleaning in piranha solution (H$_2$SO$_4$:H$_2$O$_2$, 3:1) for \qty{10}{\minute}. The membranes were then released in buffered oxide etch (7:1) for \qty{120}{\second}.

\subsection*{Coupon design}
Each coupon is a \qty{32.18}{\micro\metre} square, separated from the surrounding device layer by a \qty{250}{\nano\metre} trench (Supplementary Fig.~\ref{sfig:coupons}a,c,d). Four trapezoidal tethers bridge the trench, each \qty{2.318}{\micro\metre} wide at its base and narrowed to \qty{158}{\nano\metre} at the coupon edge. The coupon carries small holes ($a = \qty{252}{\nano\metre}$, $d = \qty{94}{\nano\metre}$) that let the buffered oxide etch reach the buried oxide during release. The small holes follow the same shift cycle as the crystal in Fig.~\ref{fig:fig2}c.

\subsection*{Transfer printing}
Coupons were picked up and stacked with a transfer printer (MTP-1003, X-Celeprint) and a PDMS stamp with a \qtyproduct{60 x 60}{\micro\metre} post. Each released coupon was picked up from the donor chip, which breaks its tethers, and the next coupon was picked up with the stack already on the stamp, so that the stack grows on the stamp from the top layer down. Successive coupons lay \qty{70}{\micro\metre} apart on the donor chip, and the stage moved between them in a single step. The finished stack was then printed onto the target by slow diagonal retraction of the stamp. No adhesive, plasma or UV-ozone treatment and no heating were used at any step. The cleaved fibre was placed in a deep-etched U-groove of a silicon carrier chip. The manufacturer specifies a 3-sigma precision of \qty{300}{\nano\metre} for the single transfer step. Before printing, the stage axis was aligned to the edges of two coupons \qty{1432}{\micro\metre} apart. An edge error of one camera pixel (\qty{0.34}{\micro\metre}) is a rotation of about \ang{0.014}, which shifts one corner of a coupon relative to the opposite corner by about \qty{8}{\nano\metre}, well below the placement error. The stacking and printing of an eight-layer device were recorded through the microscope of the transfer printer (Supplementary Video 1).

\subsection*{Optical characterization and simulations}
Reflectance and transmission spectra were acquired with a UV-visible-NIR microspectrophotometer (20/30~PV, CRAIC Technologies) through a 40$\times$ objective (numerical aperture NA~=~0.6) and a collection aperture of \qtyproduct{3 x 3}{\micro\metre} centred on the patterned region. For polarization-resolved measurements, the incident light was linearly polarized at \ang{45} to the lattice axes (and along a lattice axis in a second series), and the transmitted or reflected signal was recorded at analyser angles of 0 to \ang{90} in steps of \ang{15}. A fit of $I(\theta) = c_0 + c_1\cos 2\theta + c_2\sin 2\theta$ over the analyser angle $\theta$ gives the DOLP, $\sqrt{c_1^2+c_2^2}/c_0$.

Bright-field and dark-field micrographs (Fig.~\ref{fig:fig2}f,g) were taken in reflection with an optical microscope (ECLIPSE L200N, Nikon), a 100$\times$ objective (NA~=~0.90), a polarizer and an analyser, and a colour camera (DFK~33UX250). Transmission and polarization spectra were calculated by RCWA with grcwa~\cite{JinW2020} (Supplementary Note 4). Band structures were calculated by plane-wave expansion with MPB~\cite{Johnson2001}.

{\small
\section*{Data and code availability}
The data and code used in this study are available from the corresponding author upon reasonable request.

\section*{Acknowledgements}
The samples were fabricated and characterized at DTU Nanolab. This work was partially funded by the European Union’s Horizon Europe Research and Innovation Programme under the QPIC 1550 project (Grant Agreement No 101135785) and from the Danish National Research Foundation via the Research Centers of Excellence NanoPhoton (DNRF147).

\section*{Use of large language models}

After method development and fabrication of structures, Claude (Fable 5.2 and Opus 5.5, Anthropic) was used for literature synthesis, drafting and revising scientific claims, proofreading and editing, generation of plotting scripts, and development of numerical models. We checked all content against the data and the literature and take full responsibility for the manuscript. No process steps, lithographic masks or experimental data were generated or altered with these tools.

\section*{Author contributions}
M.G.M. conceived the idea, designed the structures and the printing process, fabricated and characterized the samples, performed the simulations, analysed the data and wrote the manuscript. E.S. acquired the funding and provided resources. Both authors reviewed and approved the final manuscript.

\section*{Competing interests}
The authors declare no competing interests.
\par}

\bibliography{Bibl_revtex}
\makeatletter
\def\@extra@b@citeb{@S}
\renewcommand\NAT@wrout[5]{\if@filesw{\let\protect\noexpand\let~\relax
  \immediate\write\@auxout{\string\bibcite{#5@S}{{#1}{#2}{{#3}}{{#4}}}}}\fi\ignorespaces}
\makeatother
\end{document}